\documentclass[journal,onecolumn]{IEEEtran}
\usepackage{amsmath,amssymb,amsthm}
\usepackage{mathtools}
\usepackage{graphicx}
\usepackage{bm}
\usepackage{bbm}
\usepackage{multirow}
\usepackage{enumitem}
\usepackage{array}
\usepackage{color}
\usepackage{url}

\theoremstyle{plain}
\newtheorem{theorem}{Theorem}
\newtheorem{prop}{Proposition}
\newtheorem{lemma}{Lemma}
\newtheorem{cor}{Corollary}
\theoremstyle{definition}
\newtheorem{example}{Example}
\newtheorem{definition}{Definition}

\begin{document}

\title{New Results on Codes Derived from $n$ vs.\ the Rest-\allowbreak Type Binary Classifiers Used for ECOC Methods}

\author{Shigeichi~Hirasawa,~\IEEEmembership{Life Fellow,~IEEE}, Gendo~Kumoi,~\IEEEmembership{Member,~IEEE}, Hideki~Yagi,~\IEEEmembership{Member,~IEEE}, Manabu~Kobayashi,~\IEEEmembership{Member,~IEEE}, and Toshiyasu~Matsushima,~\IEEEmembership{Senior Member,~IEEE}
\thanks{S. Hirasawa, M. Kobayashi, and T. Matsushima are with the Center for Data Science, Waseda University, Tokyo 169-8050, Japan (e-mail: hira@waseda.jp).}
\thanks{G. Kumoi is with Nagaoka University of Technology, Nagaoka, Niigata 940-2137, Japan.}
\thanks{H. Yagi is with The University of Electro-Communications, Chofu, Tokyo 182-8585, Japan.}
\thanks{This paper was presented in part at the 48th Symposium on Information Theory and its Applications (SITA2025), Fukushima, Japan, Nov.\ 2025.}
}

\maketitle{}

\begin{abstract}
Consider a method to solve the $M$-value ($M \ge 3$) classification problem by introducing the concept of error-correcting codes, known as the ECOC (Error-Correcting Output Codes) method using $N$ binary $n$ vs. the Rest-type classifiers. Codes obtained utilizing an $M \times N$ codeword table are called $\boldsymbol{n}$vR codes. 
We give a recursive construction of their codeword tables and show that the resulting codes are nonlinear, equidistant, and constant-weight except when $n = M/2$ ($M$: even).
We further show that concatenating the codeword tables of $\boldsymbol{n}$vR codes for distinct $n$ preserves these properties as well as the validity for ECOC, and that a family of the resulting codes maximizes the minimum distance among all valid codeword tables of the same size.
We evaluated the properties of these codes, in particular their minimum distance and asymptotic distance properties, and found that the $\boldsymbol{n}$vR codes have many interesting properties. We conclude that they have excellent performance.
\end{abstract}

\begin{IEEEkeywords}
Multi-valued Classification, Error-Correcting Output Coding (ECOC), Binary Classifier, $n$ vs.\ the Rest Classifier, Distance Ratio Profile
\end{IEEEkeywords}

\section{Introduction}
We consider the ECOC (Error-Correcting Output Codes) method \cite{dietterich1994solving} that realizes $M$-value ($M \geq 3$) classification by combining $N$ ($N \geq 3$) binary classifiers of $n$ ($n \geq 1$) vs.\ the Rest-type. The binary classifier that classifies $M$ classes into $n$ classes versus the remaining $M-n$ classes is the simplest classifier. The ECOC method provides a way to apply the concept of error-correcting codes to multi-value classification problems and solve them utilizing a wide range of knowledge.

In this paper, we represent the ECOC construction method using $n$ vs.\ the Rest binary classifiers with a codeword table, and call the obtained set of codewords the \textbf{$\boldsymbol{n}$vR code} \cite{kumoi2023performance}. 
From the generation method of codewords, the $n$vR code is an equidistant code \cite{SemakovZinoviev1968, Stinson2026}, and the codeword table given by our recursive construction yields a nonlinear code, which is a constant-weight code \cite{Brouwer1990} except for the case where $n = M/2$ ($M$: even).
Furthermore, we clarify interesting properties such as obtaining an exhaustive code by concatenating the codeword tables of the $n$vR codes.
We also determine the code parameters of the $n$vR code, clarify its application range, and compare it with simplex codes and codes obtained from Hadamard matrices for relatively small code length $N$.
As a result, we show that the $n$vR code, designed under the constraint of being used for ECOC, possesses numerous distinctive features and superior performance as a single error-correcting code when compared with conventional error-correcting codes such as BCH codes.

Regarding previous studies, the $n$vR code was introduced in \cite{kumoi2023performance} and its preliminary results, mainly on its construction and its performance in multiclass classification, were reported in \cite{Hirasawa2025S}. This paper focuses on its properties as an error-correcting code: in addition to the results in \cite{Hirasawa2025S}, we completely give the recursive construction of the codeword tables (Definition \ref{def:construction}), the concatenation of $n$vR codes, which includes the exhaustive code (Proposition~\ref{prop1} and Corollary~\ref{cor1}), its optimality in minimum distance (Proposition~\ref{prop2}), and the asymptotic distance properties. Note that the $n$vR code with $n = \lfloor M/2 \rfloor$ is equivalent to the shortest fair weak flip code in \cite{Lin2018} (see also \cite{Shannon1967}), where its equidistance and that of the exhaustive code were also shown.

\section{Codeword Tables}
\subsection{Construction and Properties of Codeword Tables}

The $n$vR code for given $M$ is  defined by the codeword table $W = [w_{ij}]$, which consists of $M$ rows and $N$ columns of codewords and determines its properties and performance. Here, we assume binary symbols $w_{ij} \in \{0, 1\}$. We denote the $i$-th row of $W$ as $\boldsymbol{c}_i = (w_{i1}, w_{i2}, \dots, w_{iN})$ and the $j$-th column as $\boldsymbol{d}_j = (w_{1j}, w_{2j}, \dots, w_{Mj})^\top$. The former is the $i$-th codeword vector, and the latter is the $j$-th classifier vector. Here, $\top$ indicates transpose.

Now, for an arbitrary binary vector $\boldsymbol{u} = (u_1, u_2, \dots,$ $ u_L)$ of length $L$, we define a binary vector $\boldsymbol{u}^\mathsf{C} = (u_1^\mathsf{C}, u_2^\mathsf{C},$ $\dots, u_L^\mathsf{C})$ of length $L$, where $u_l^\mathsf{C} = 0$ if $u_l = 1$, and $u_l^\mathsf{C} = 1$ if $u_l = 0$ ($l = 1, 2, \dots, L$), and call it the complement of $\boldsymbol{u}$.

A codeword table containing no redundant columns is said to be valid.
The following lemma stems from a property unique to the ECOC method, and leads to interesting properties of the $n$vR code. 
The column vectors specified in (i) and (ii) are clearly redundant ones that do not contribute to classification performance. The one specified in (iii) is redundant because $\boldsymbol{d}_{j}$ and $\boldsymbol{d}^\mathsf{C}_j$ have the same classification boundary, and their outputs are strongly correlated.\footnote{The Hamming distance between $\boldsymbol{d}_{j}$ and $\boldsymbol{d}_{j^{\prime}}$ $(j \neq j')$ should be large, and the Hamming distance between $\boldsymbol{d}^\mathsf{C}_j$ and $\boldsymbol{d}^\mathsf{C}_{j^{\prime}}$ should also be large~\cite{dietterich1994solving}.}

\begin{lemma} {\rm \cite{dietterich1994solving}} {\rm \textbf{(Column operations).}}  \label{lemma:column_op}
A valid codeword table $W$ does \textbf{not} contain the following column vectors: 
\begin{enumerate}
   \item[{\rm (i)}] Identical column vectors,
   \item[{\rm (ii)}] All-zero and all-one column vectors,
   \item[{\rm (iii)}] If $\boldsymbol{d}_j$ is included, the column vector such that $\boldsymbol{d}_{j^\prime} = \boldsymbol{d}_j^\mathsf{C}$.
   \qed
\end{enumerate}
\end{lemma}

In the following, the codeword table of the $n$vR code with $M$ classes satisfying Lemma \ref{lemma:column_op} is denoted by $W_n^{(M)}$, which is represented by the conventional coding parameters $(N, K, D)$, where $N$ is the code length, $K$ is the number of information symbols, and $D$ is the (designed) minimum distance.

As shown later in Example~\ref{exam2}, for a given $M$, the $n$vR code yields a specific codeword table $w_n^{\mathrm{r}(M)}$ that satisfies Lemma~\ref{lemma:column_op}. We define the set $W_n^{(M)}$ containing these tables as follows:
\begin{definition} \label{def:equivanence}
$W_n^{(M)}$ is the set of all codeword tables equivalent to a representative element $w_n^{*(M)}$. Here, ``equivalent codeword tables'' are limited to those \emph{obtained by \textbf{permuting} bit positions within the row vectors and by \textbf{complementing} the column vectors}.\footnote{As the representative element $w_n^{*(M)}$, we take the codeword table in $W_n^{(M)}$ whose first row is the all-zero vector and whose columns are arranged in increasing order of their binary values, read with the first row as the most significant bit (see \eqref{eq:W_exh} in Example \ref{exam1}). Such a table exists and is unique: complementing every column whose first entry is 1 makes the first row all-zero, and the column order is then fixed. \\ 
\quad Permuting the row vectors, i.e., reassigning the codewords to the classes, also leaves the code parameters unchanged. We do not include it in Definition \ref{def:equivanence}, since for the $n$vR codes and the exhaustive code it is already covered: a row permutation maps the set of all columns of weight $n$ onto itself (and, for $n = M/2$, complementary pairs onto complementary pairs), so the resulting table is equivalent to the original one in the sense of Definition \ref{def:equivanence}.}
\end{definition}

\subsection{Exhaustive Codes \cite{dietterich1994solving}} \label{sec2-B}

Consider a matrix consisting of all $2^M$ column vectors of length $M$. The $M  \times  N$ ($N = 2^{M - 1} - 1$) codeword table $W_{\rm exh}^{(M)}$ obtained by performing column operations from this matrix gives the $(2^{M - 1} - 1, \log_2 M, 2^{M-2})$ \textbf{exhaustive code}.\footnote{The minimum distance $2^{M-2}$ is also derived in the proof of Corollary~\ref{cor1} (Appendix~\ref{ap:proof_cor1}); see also \cite[Cor.~37]{Lin2018}.}

\noindent
\begin{example} \label{exam1}
    When $M = 5$, the representative element  $w_\text{exh}^{*(5)}$ (in $W_\text{exh}^{(5)}$) of the exhaustive code with $N = 15$ and $D = 8$ is shown in \eqref{eq:W_exh}.
\begin{align}\label{eq:W_exh}
w_\text{exh}^{*(5)} = \left[\begin{matrix}
0, 0, 0, 0, 0, 0, 0, 0, 0, 0, 0, 0, 0, 0, 0\\
0, 0, 0, 0, 0, 0, 0, 1, 1, 1, 1, 1, 1, 1, 1\\
0, 0, 0, 1, 1, 1, 1, 0, 0, 0, 0, 1, 1, 1, 1\\
0, 1, 1, 0, 0, 1, 1, 0, 0, 1, 1, 0, 0, 1, 1\\
1, 0, 1, 0, 1, 0, 1, 0, 1, 0, 1, 0, 1, 0, 1\\
\end{matrix}\right] \in W_\text{exh}^{(5)}.
\end{align}
\end{example}

\section{Recursive Construction of $n$vR Codes and Their Properties}
\subsection{Generation Method of Codeword Tables for $n$vR Code} \label{sec3-A}

The codeword table\footnote{The superscript $\mathrm{r}$ indicates
the specific codeword table generated by the recursive construction of
Definition~\ref{def:construction}, which is distinguished from the representative element $w_n^{*(M)}$ and from the set $W_n^{(M)}$ in Definition~\ref{def:equivanence}. The same superscript is also
attached to the matrices $\tilde{w}_n^{\mathrm{r}(M)}$ used in the construction.} $w_n^{\mathrm{r}(M)}$ of the $n$vR code with the number of codewords (the number of classes) $M$ and code length $N$ (the number of binary classifiers)  is given by the following definition, divided into cases (a) $n=1$, (b) $2 \le n < M/2$, and (c) $n = M/2$. Here, we denote an all-ones vector of length $\ell$ as $1^\ell$, an all-zeros vector of length $\ell$ as $0^\ell$, and a $k  \times  k$ identity matrix as $I_k$.

\begin{definition}[\textbf{Recursive Construction Method of $\boldsymbol{n}$vR Code}] \label{def:construction}
Define $\tilde{w}_0^{\mathrm{r}(m)} = (0^m)^\top$ and $\tilde{w}_m^{\mathrm{r}(m)} = (1^m)^\top$ for $m \ge 1$, and for $M \ge 2$ and $1 \le n < M$:\footnote{In particular, for $n = 1$, \eqref{eq:tool_matrix} involves only $\tilde{w}_0^{\mathrm{r}(M-1)}$ and $\tilde{w}_1^{\mathrm{r}(M-1)}$, and yields $\tilde{w}_1^{\mathrm{r}(M)} = I_M$.}
\begin{equation}
\tilde{w}_n^{\mathrm{r}(M)} = \begin{bmatrix}
    1^{N_1} & 0^{N_2} \\
    \tilde{w}_{n-1}^{\mathrm{r}(M-1)} & \tilde{w}_{n}^{\mathrm{r}(M-1)}
\end{bmatrix}, \label{eq:tool_matrix}
\end{equation}
where $N_1 = \binom{M-1}{n-1}, N_2 = \binom{M-1}{n}$. For $M \ge 3$, using matrices $\tilde{w}_n^{\mathrm{r}(m)} ~(m=M-1,M)$, we construct the codeword table of the $n$vR code as follows:

\noindent
(a) When $n=1$, let $w_1^{\mathrm{r}(M)} = \tilde{w}_1^{\mathrm{r}(M)}$.

\noindent
(b) When $2 \le n < M/2$:
\begin{equation}
w_n^{\mathrm{r}(M)} = \tilde{w}_n^{\mathrm{r}(M)}.  \label{eq:constructed_matrix}
\end{equation}

\noindent
(c) When\footnote{Equation~\eqref{eq:half_vs_rest} gives the Half vs.\ the Rest code \cite{Hirasawa2025S} of Corollary~\ref{cor5}. For $n = M/2$, each column of the right half of \eqref{eq:tool_matrix} is the complement of a column of the left half. Therefore, only the left half remains after the column operations of Lemma~\ref{lemma:column_op}.} $n=M/2$:
\begin{equation}
w_n^{\mathrm{r}(M)} = \begin{bmatrix}
    {1^{N_1}} \\
    \tilde{w}_{n-1}^{\mathrm{r}(M-1)}
\end{bmatrix}. \label{eq:half_vs_rest}
\end{equation}
\qed
\end{definition}

In what follows, we assume the codeword table $w_n^{\mathrm{r}(M)}$ generated by Definition \ref{def:construction}.\footnote{For $M/2 < n < M$, the codeword table is likewise given by $w_n^{\mathrm{r}(M)} = \tilde{w}_n^{\mathrm{r}(M)}$, as in (b). Since this table is obtained from $w_{M-n}^{\mathrm{r}(M)}$ by interchanging 0's and 1's (and reversing the column order), it belongs to $W_{M-n}^{(M)}$; hence it suffices to consider $1 \le n \le M/2$.}
\noindent
\begin{example} \label{exam2}
Examples of the $n$vR codes are shown. When $M=5$, $w_1^{\mathrm{r}(5)}$ and $w_2^{\mathrm{r}(5)}$ are as follows:
\begin{align*}
 w_1^{\mathrm{r}(5)} &= \left[\begin{matrix}
1,0,0,0,0\\
0,1,0,0,0\\
0,0,1,0,0\\
0,0,0,1,0\\
0,0,0,0,1
\end{matrix}\right] \in W_1^{(5)}, \\
 w_2^{\mathrm{r}(5)} &= \left[\begin{matrix}
1,1,1,1,0,0,0,0,0,0\\
1,0,0,0,1,1,1,0,0,0\\
0,1,0,0,1,0,0,1,1,0\\
0,0,1,0,0,1,0,1,0,1\\
0,0,0,1,0,0,1,0,1,1
\end{matrix}\right] \in W_2^{(5)}.
\end{align*}
\end{example}

\subsection{Code Parameters and Properties of $n$vR Codes}
From the construction method of codeword tables shown in Section \ref{sec3-A}, the following theorem is obtained:

\noindent
\begin{theorem}[\textbf{Code Parameters of $\boldsymbol{n}$vR Codes}] \label{theorem1}
Given $M \ge 3$ and $1 \le n \le M/2$, the code parameters of the $n$vR code by the codeword table $w_n^{\mathrm{r}(M)}$ (and hence by every codeword table in $W_n^{(M)}$) are given by the following formulas:
\begin{align}
N &= \left\{ \! \! \!
 \begin{array}{ll}
\binom{M}{n}, & 1\le n < M/2;\\
\binom{M}{n}/2, & n = M/2,
\end{array}
\right. \label{eq:code_length} \\
K &= \log_2 M, \label{eq:info_length} \\
D &= \left\{ \! \! \!
\begin{array}{ll}
2 \binom{M-2}{n-1}, &  \!\! 1 \le n < M/2;\\
\binom{M-2}{n-1}, & \!\! n = M/2,
\end{array}
\right. \label{eq:min_distance}
\end{align}
where $N$, $K$, and $D$ represent the code length, the number of information symbols, and the minimum distance, respectively.
\end{theorem}
\noindent
\textbf{(Proof)} See Appendix \ref{ap:proof_theo1}. \qed

\smallskip
Also, from the construction method of codeword tables, the following results are obtained:

\begin{cor} \label{cor2}
The $n$vR codes given by $w_n^{\mathrm{r}(M)}$ are \textbf{nonlinear} codes.
\end{cor}
\noindent
\textbf{(Proof)} 
Every row of $w_n^{\mathrm{r}(M)}$ has positive weight (cf.\ Corollary \ref{cor4}); therefore, the code does not contain the zero codeword and hence is not linear. \qed

\begin{cor} \label{cor3}
    The $n$vR codes are \textbf{equidistant} codes. Moreover, their Hamming distance equals the minimum distance $D$.
\end{cor}
\noindent
\textbf{(Proof)} 
Appendix \ref{ap:proof_theo1} shows that the Hamming distance between any two distinct rows of $w_n^{\mathrm{r}(M)}$ equals $D$ in \eqref{eq:min_distance}, independently of the pair of rows. Hence the code is equidistant.\footnote{See also \cite[Cor.~2.9]{Stinson2026} for $1 \le n < M/2$, and \cite[Cor.~40]{Lin2018} and \cite[p.~529]{Shannon1967} for the Half vs. the Rest code with $n = M/2$.} \qed

\begin{cor} \label{cor4}
The $n$vR codes given by $w_n^{\mathrm{r}(M)}$ are \textbf{constant-weight} codes except for the case $n=M/2$ ($M$: even). For $1 \le n < M/2$, the constant weight is $\binom{M-1}{n-1}$.
\end{cor}
\noindent
\textbf{(Proof)} 
For $n < M/2$, row $i$ of $w_n^{\mathrm{r}(M)} = \tilde{w}_n^{\mathrm{r}(M)}$ has a 1 exactly in the columns of weight $n$ whose $i$-th entry is 1. Therefore, every row has weight $\binom{M-1}{n-1}$ and the code is constant-weight. For $n = M/2$, the first row of~\eqref{eq:half_vs_rest} has weight $N_1 = N$, whereas each of the other rows has weight $\binom{M-2}{n-2} < N$; hence the codeword table~\eqref{eq:half_vs_rest} is not constant-weight.\qed

\smallskip
When $n = M/2$ ($M$: even), as shown in \eqref{eq:half_vs_rest}, it has an all-ones codeword and is not a constant-weight code.

\subsection{Concatenation of Codeword Tables} \label{sec3-C}
In this subsection, we consider codes obtained by concatenating the codeword tables of $n$vR codes for distinct partition sizes, which include the exhaustive code as a special case.

\noindent
\begin{prop} \label{prop1}
For a nonempty subset $S \subseteq \{1, 2, \dots, \lfloor M/2 \rfloor\}$, let $[w_n^{\mathrm{r}(M)}]_{n \in S}$ be the codeword table obtained by concatenating the codeword tables $w_n^{\mathrm{r}(M)}$ for $n \in S$. Then $[w_n^{\mathrm{r}(M)}]_{n \in S}$ is valid in the sense of Lemma~\ref{lemma:column_op} and yields a nonlinear equidistant code with $N_S = \sum_{n \in S} N_n$ and $D_S = \sum_{n \in S} D_n$, which is a constant-weight code if and only if $M/2 \notin S$, where $N_n$ and $D_n$ denote $N$ and $D$ in Theorem~\ref{theorem1}, respectively.
\end{prop}
\noindent
\textbf{(Proof)} See Appendix \ref{ap:proof_prop1}. \qed

Proposition~\ref{prop1} also clarifies the structure of the exhaustive code as follows.

\noindent
\begin{cor} \label{cor1}
   For $S = \{1, 2, \ldots, \lfloor M/2 \rfloor\}$, the code of Proposition~\ref{prop1} is equivalent to the exhaustive code. That is, up to permutation of the bit positions within the row vectors and complementation of the column vectors, a codeword table of the exhaustive code $w_{\rm exh}^{*(M)}$ for a given $M$ is given by $[w_1^{\mathrm{r}(M)}, w_2^{\mathrm{r}(M)}, \dots, {w_{\lfloor M/2 \rfloor}^{\mathrm{r}(M)}}]$.
\end{cor}
\noindent
\textbf{(Proof)} See Appendix \ref{ap:proof_cor1}. \qed

Corollary~\ref{cor1} is illustrated by the following example for $M = 5$.

\smallskip
\noindent
\begin{example} \label{exam3}
By concatenating the codeword tables $w_1^{\mathrm{r}(5)}, w_2^{\mathrm{r}(5)}$ of the $n$vR codes described in Example \ref{exam2}, we obtain the codeword table $[w_1^{\mathrm{r}(5)}, w_2^{\mathrm{r}(5)}]$, which is equivalent to $w_{\rm exh}^{*(5)}$ in \eqref{eq:W_exh} of the $(15, \log_2 5, 8)$ exhaustive code.
\end{example}

Since a column of weight $n \le \lfloor M/2 \rfloor$ distinguishes $n(M-n)$ pairs of codewords, which increases with $n$, the codes in Proposition~\ref{prop1} with the largest partition sizes are optimal in the following sense.

\begin{prop} \label{prop2}
For $1 \le t \le \lfloor M/2 \rfloor$, let $S_t = \{t, t+1, \dots, \lfloor M/2 \rfloor\}$. Among all $M \times N_{S_t}$ codeword tables that are valid in the sense of Lemma~\ref{lemma:column_op}, $[w_n^{\mathrm{r}(M)}]_{n \in S_t}$ maximizes the minimum distance.
\end{prop}
\noindent
\textbf{(Proof)} See Appendix \ref{ap:proof_prop2}.\footnote{For $t = \lfloor M/2 \rfloor$, this also follows from \cite[Cor.~46]{Lin2018}, where repeated columns are allowed.} \qed

Thus, under the constraint of Lemma~\ref{lemma:column_op}, the $n$vR codes serve as building blocks of optimal codes: concatenating their codeword tables in decreasing order of $n$ yields a nested family of codes with the largest minimum distance, ranging from the $n$vR code with $n = \lfloor M/2 \rfloor$ to the exhaustive code.

\section{Characteristics and Performance of $n$vR Codes}

\subsection{Properties of $n$vR Codes for $1 \le n < M/2$}

The code parameters of the simplex code and the Hadamard code\footnote{We call the code obtained from the codeword table of a Hadamard matrix, with $+1 \to 0$ and $-1 \to 1$, the Hadamard code. \label{fn:had}} are as follows.

When $N=2^m-1$ ($m \geq 2$ is an integer), the following simplex code exists. The simplex code is an equidistant code and satisfies the Plotkin bound \cite{Berlekamp2015} with equality.\footnote{The simplex code, given as the dual code of a Hamming code, is a linear code.} Here, $M=N+1$.
\begin{equation}
\text{\textbf{Simplex code}:}\ \left(N,\ \log_2 (N+1),\ (N+1)/2\right) ~\text{code}\label{eq:simplex}
\end{equation}

If a Hadamard matrix of order $N=4\ell$ exists, where $\ell \ge 2$ is an integer, the following Hadamard code is obtained.\footnote{A Hadamard matrix of order $N$ is an $N \times N$ matrix with entries $\pm 1$ whose rows are mutually orthogonal; the codeword table of the Hadamard code is obtained from it as in footnote~\ref{fn:had}. The Hadamard code, and the code of length $N-1$ obtained by deleting its all-zero first column, are in general nonlinear. The Hadamard conjecture, which asserts that a Hadamard matrix exists for every order $N = 4\ell$, remains open. Hadamard matrices are known for every order $N = 4\ell \le 2000$: the twelve orders in this range for which no example had been known, 668, 716, 892, 1132, 1244, 1388, 1436, 1676, 1772, 1916, 1948, and 1964, were announced in 2026 by Alp\"{o}ge and collaborators (see \cite{OEIS_A007299} and the links therein). A library of Hadamard matrices is available in \cite{Sloane}.} Here, $M=N$.
\begin{equation}
\text{\textbf{Hadamard code}:}\ \left(N,\ \log_2 N,\ N/2\right) ~\text{code} \label{eq:hadamard}
\end{equation}
Table \ref{tab:hadamard12} shows the case of $M=12$.

\begin{table}[htb]
\caption{Codeword table of the Hadamard code obtained from the Hadamard matrix $H_{12}$ ($M=12$) \cite{Berlekamp2015} ($+1\to0$, $-1\to1$ converted). The columns to the right of the heavy vertical rule (columns 2--12) show an equidistant code obtained by removing the all-$0$ first column \cite{Berlekamp2015}.}
\label{tab:hadamard12}
\begin{center}
\renewcommand{\arraystretch}{1.05}
\begin{tabular}{c!{\vrule width 1.2pt}ccccccccccc}
0&0&0&0&0&0&0&0&0&0&0&0\\
0&1&1&0&1&1&1&0&0&0&1&0\\
0&1&0&1&1&1&0&0&0&1&0&1\\
0&0&1&1&1&0&0&0&1&0&1&1\\
0&1&1&1&0&0&0&1&0&1&1&0\\
0&1&1&0&0&0&1&0&1&1&0&1\\
0&1&0&0&0&1&0&1&1&0&1&1\\
0&0&0&0&1&0&1&1&0&1&1&1\\
0&0&0&1&0&1&1&0&1&1&1&0\\
0&0&1&0&1&1&0&1&1&1&0&0\\
0&1&0&1&1&0&1&1&1&0&0&0\\
0&0&1&1&0&1&1&1&0&0&0&1\\
\end{tabular}
\end{center}
\end{table}

\begin{figure}[htb]
\begin{center}
\includegraphics[width=10cm]{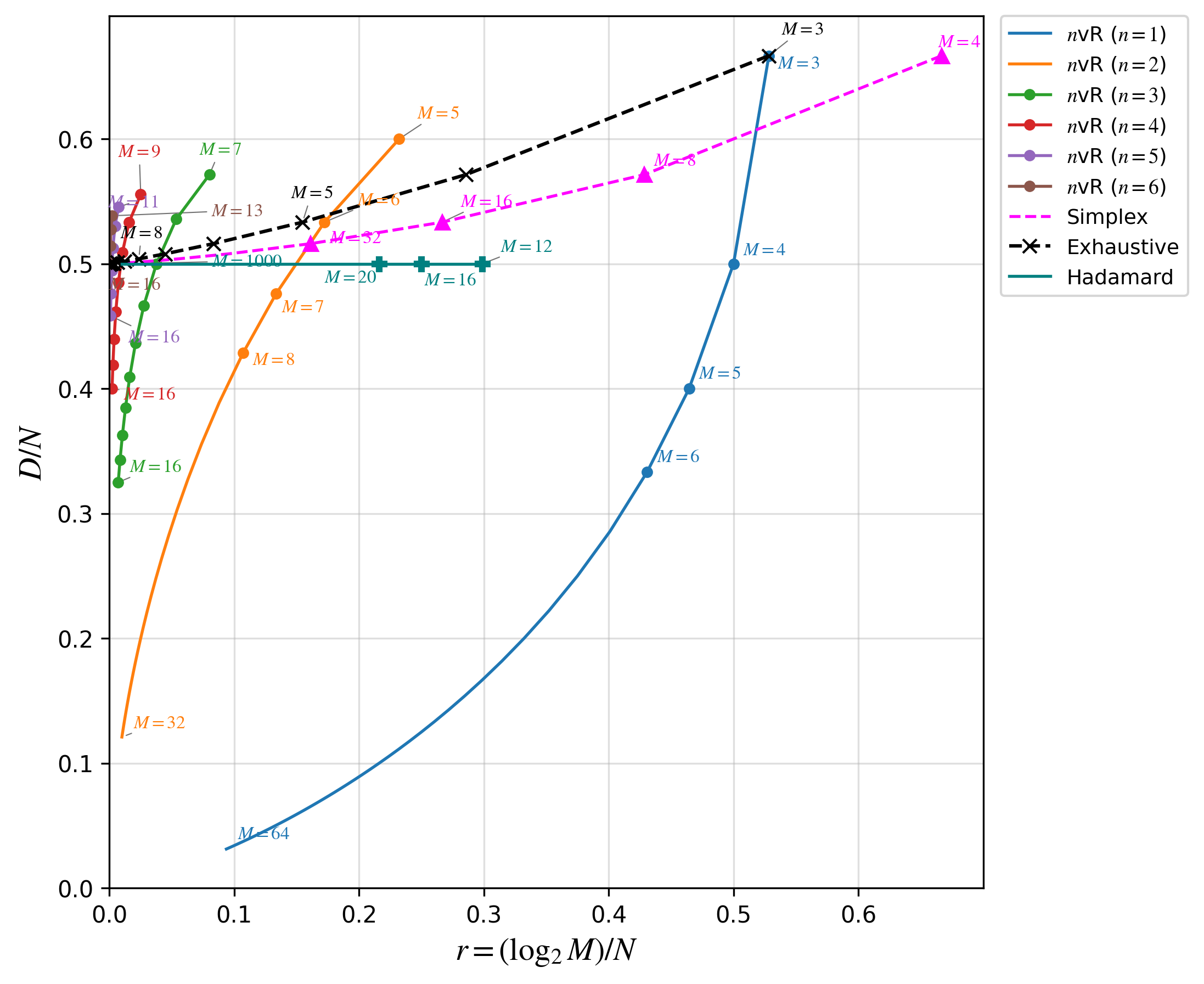}
\caption{Distance ratio profiles of the $n$vR codes ($1 \le n < M/2$), the exhaustive codes, the simplex codes, and the Hadamard codes.}
\label{fig:ch4_profile}
\end{center}
\end{figure}

Figure \ref{fig:ch4_profile} shows the distance ratio profile of the $n$vR codes, the exhaustive codes, the simplex codes, and the Hadamard codes, with $M$ as a parameter. Here, the horizontal axis is the coding rate $r=(\log_2 M)/N$ [bits] and the vertical axis is the distance ratio $D/N$.

\subsection{Properties of $n$vR Codes for $n=M/2$ and Its Neighborhood}

From Theorem \ref{theorem1}, the following corollary is immediately obtained for $n = M/2$.\footnote{Adding the first codeword to every codeword (i.e., complementing the columns whose first entry is 1) turns the codes of Corollaries~\ref{cor5} and~\ref{cor6} into the fair weak flip codes of~\cite[Definitions~12 and~16]{Lin2018} in which every weak flip column appears exactly once; for example, for $M = 8$ the halfvR code is equivalent to the fair weak flip code with $N = 35$ and $D = 20$ in~\cite[Example~20]{Lin2018}. The equidistance and the Plotkin optimality of these codes are also shown in~\cite[Cors.~40 and~46]{Lin2018}. Such codeword tables, consisting of all columns of weight $\lfloor M/2 \rfloor$, were used by Shannon et al.~\cite[p.~529]{Shannon1967} in their analysis of zero-rate error exponents; for even $M$, their table contains both columns of each complementary pair and is thus equivalent to the halfvR codeword table repeated twice.}

\begin{cor}[\textbf{Half vs.\ the Rest code}: halfvR code] \label{cor5} 
When $n=M/2$, where $M \ge 4$ is even, the $n$vR code is the Half vs.\ the Rest code:
\begin{equation}
\left(\binom{M}{n}\Big/2,\ \log_2 M,\ \binom{M-2}{n-1}\right) \text{code.} \label{eq:halfvR}
\end{equation}
\qed
\end{cor}
\noindent

\smallskip
Similarly, in the neighborhood of $n = M/2$, we show the following corollaries.

\begin{cor} \label{cor6}
When $n=(M-1)/2$ ($M$: odd), the following $n$vR code is obtained:
\begin{equation}
\left(\binom{M}{(M-1)/2},\ \log_2 M,\ 2\binom{M-2}{(M-3)/2}\right)\text{code.}
\end{equation}
\qed
\end{cor}

\begin{cor} \label{cor7}
When $n=(M-2)/2$ ($M$: even), the following $n$vR code is obtained:
\begin{equation}
\left(\binom{M}{(M-2)/2},\ \log_2 M,\ 2\binom{M-2}{(M-4)/2}\right)\text{code.}
\end{equation}
\qed
\end{cor}

\begin{figure}[htb]
\begin{center}
\includegraphics[width=10cm]{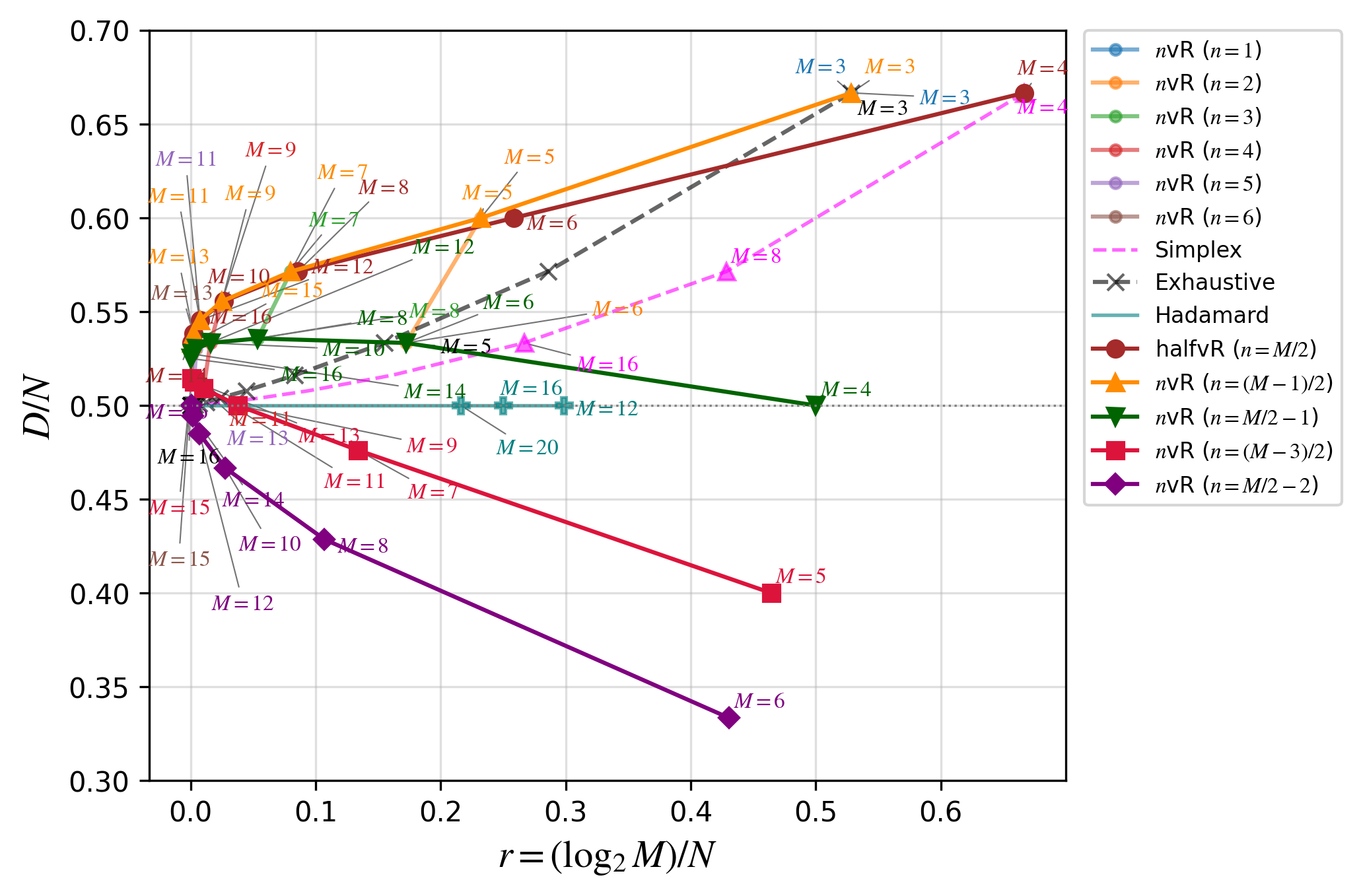}
\caption{Distance ratio profiles of the $n$vR codes with $n=M/2-2$, $M/2-1$, $M/2$, $(M-1)/2$, and $(M-3)/2$ in the range $0.3 \le D/N \le 0.7$, with the curves of Fig.\ \ref{fig:ch4_profile} (for $D/N>0.5$) drawn in the background.}
\label{fig:ch4_profile_zoom}
\end{center}
\end{figure}

Figure~\ref{fig:ch4_profile_zoom} shows the distance ratio profiles of the halfvR code and its neighboring codes, together with those of the exhaustive, simplex, and Hadamard codes, over the range $0.3 \le D/N \le 0.7$, with $M$ as the parameter. The portions of the curves from Fig.~\ref{fig:ch4_profile} with $D/N > 0.5$ are shown in the background.

\begin{figure*}[!t]
\begin{center}
\includegraphics[width=0.9\textwidth]{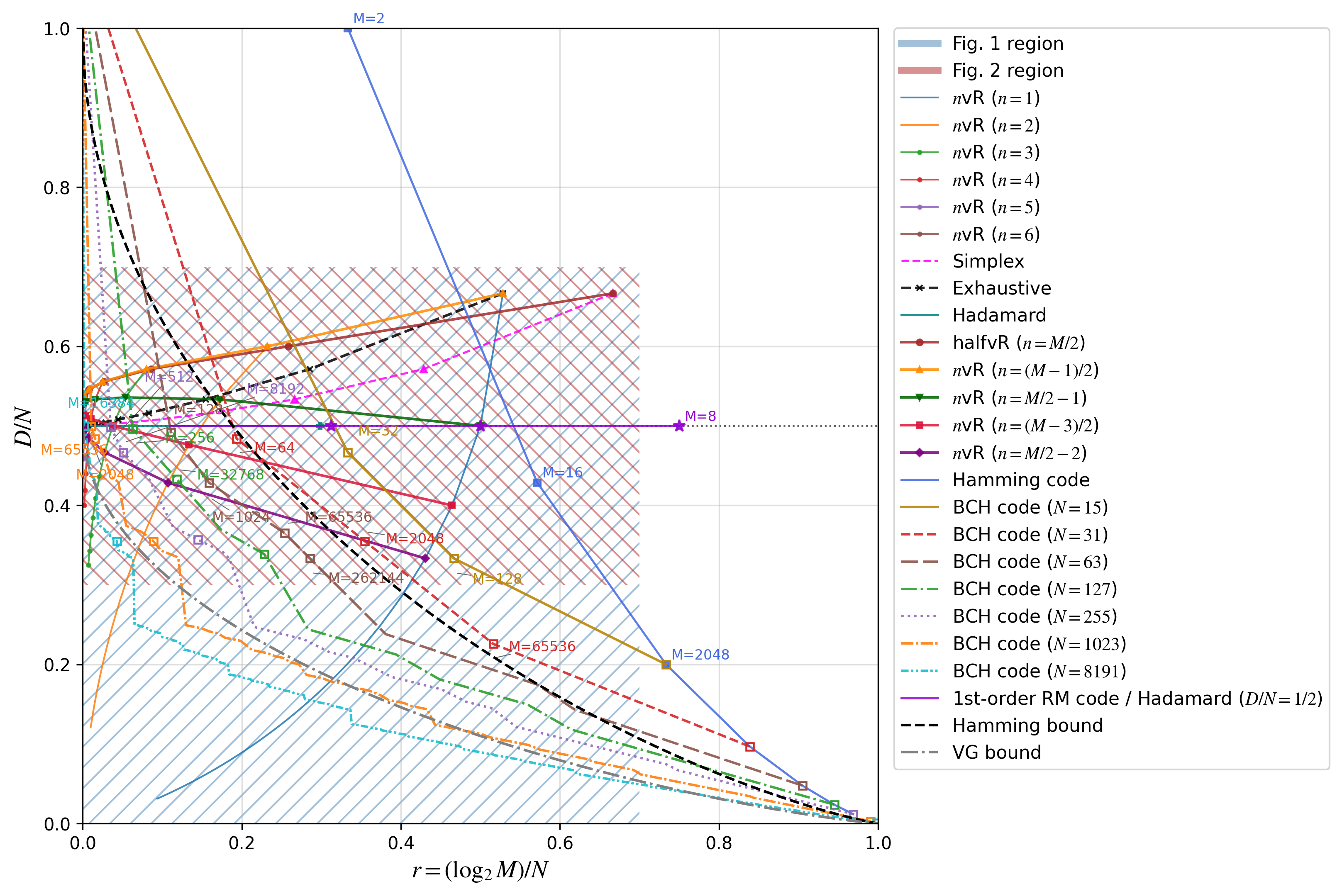}
\caption{Distance ratio profiles of the $n$vR codes and well-known codes such as Hamming codes and BCH codes, with $M$ as the parameter. The single-hatched blue region corresponds to the area shown in Fig.~\ref{fig:ch4_profile}, and the cross-hatched region (overlapping pink and blue hatching, $0.3 \le D/N \le 0.7$) corresponds to the area shown in Fig.~\ref{fig:ch4_profile_zoom}. All curves are drawn from codes of finite length. Each BCH curve is drawn for a fixed code length $N = 2^m - 1$ ($N = 15, 31, 63, 127, 255, 1023, 8191$), with the number of correctable errors $t$ varying along the curve, so that the curve is the upper envelope of the BCH codes of that length; the upper end of each curve is the repetition code ($M=2$). Squares mark BCH codes whose $M$ is written beside them; $M$ is omitted where it is too large to print. The Hamming bound and the VG bound are asymptotic ($N \to \infty$) expressions, so codes of finite length may lie on either side of them.}
\label{fig:Distance-ratio}
\end{center}
\end{figure*}

\subsection{Asymptotic Properties of $n$vR Codes}

From Theorem \ref{theorem1}, after a little manipulation of the binomial coefficients, the distance ratio $D/N$ is given by the following formula regardless of the parity of $M$:
\begin{equation}
D/N = \frac{2n(M-n)}{M(M-1)}. \label{eq:distance_ratio}
\end{equation}

Next, we consider the asymptotic distance ratio: 
\begin{align}
    \delta(r) = \lim_{N \to \infty} D/N
\end{align}
where $N \to \infty$ also means $M \to \infty$.

First, it is clear that the asymptotic coding rate satisfies\footnote{Here, $+(x)$ means that the quantity converges to $x$ from above, i.e., it approaches $x$ while remaining strictly greater than $x$.}
\begin{align}
    r = (\log_2 M)/N \to +(0) ~~~{(N \to \infty)}. \label{eq:asymptotic_rate}
\end{align} 
Then, we denote the asymptotic distance ratios by $\delta_{\rm exh}(0)$ for the exhaustive code, $\delta_{\rm simp}(0)$ for the simplex code, etc.
From the description in Section \ref{sec2-B}, the exhaustive code satisfies
\begin{equation}
\delta_\text{exh}(0) = \lim_{M \to \infty} \frac{2^{M-2}}{2^{M-1}-1} = + \left(\frac{1}{2}\right). \label{eq:delta_exh}
\end{equation}
Similarly, from \eqref{eq:simplex}, the simplex code satisfies
\begin{equation}
\delta_\text{simp}(0) = \lim_{M \to \infty} \frac{(N+1)/2}{N} = + \left(\frac{1}{2}\right),
\end{equation}
and from \eqref{eq:hadamard}, the Hadamard code satisfies
\begin{equation}
\delta_\text{Had}(0) = \lim_{M \to \infty} \frac{N/2}{N} = \frac{1}{2}.
\end{equation}
Next, from \eqref{eq:distance_ratio}, the halfvR code satisfies $D/N = \frac{M}{2(M-1)}$ and therefore
\begin{equation}
\delta_\text{halfvR}(0) =  + \left(\frac{1}{2}\right). \label{eq:delta_halfvR}
\end{equation}
Moreover, for the concatenated codeword tables of the $n$vR codes in Proposition~\ref{prop2}, $D_{S_t}/N_{S_t}$ is the average of $D_n/N_n$ in \eqref{eq:distance_ratio} over $n \in S_t$ weighted by $N_n$, and $D_n/N_n$ is increasing in $n$ for $n \le \lfloor M/2 \rfloor$; hence, for every $1 \le t \le \lfloor M/2 \rfloor$,
\begin{equation}
\frac{1}{2} < \frac{2^{M-2}}{2^{M-1}-1} \le \frac{D_{S_t}}{N_{S_t}} \le \frac{2\lfloor M^2/4 \rfloor}{M(M-1)}, \label{eq:asymptotic_concat}
\end{equation}
where the lower and upper bounds are attained for $t = 1$ and $t = \lfloor M/2 \rfloor$, respectively. Since both bounds converge to $1/2$, we have $\delta_{S_t}(0) = +(1/2)$ for any choice of $t = t(M)$, which connects \eqref{eq:delta_exh} and \eqref{eq:delta_halfvR}.
Finally, for the neighboring $n$vR codes, using a fixed positive constant $c > 0$ and Corollaries \ref{cor6} and \ref{cor7}, we obtain the following\footnote{Throughout this paper, unless otherwise stated, $O(\cdot)$ denotes a nonnegative quantity, i.e., $f(M) = O(g(M))$ implies $f(M) \ge 0$ for sufficiently large $M$.}:
\begin{itemize}
    \item when $M$ is even, substituting $n=M/2-c$,
    \begin{align}
    D/N &= \frac{M}{2(M-1)} - \frac{2c^2}{M(M-1)} \notag\\
        &= \frac{1}{2} + O(1/M) - O(1/M^2) \notag \\
        &\to  + \left(\frac{1}{2}\right) \quad (M \to \infty),
    \end{align}
    \item when $M$ is odd, substituting $n=(M-1)/2-c$,
    \begin{align}
    D/N &= \frac{M+1}{2M} - \frac{2c(1+c)}{M(M-1)} \notag\\
        &= \frac{1}{2} + O(1/M) - O(1/M^2) \notag \\
        &\to  + \left(\frac{1}{2}\right) \quad (M \to \infty),
    \end{align}
\end{itemize}
and in either case, denoting by $\delta_{\mathrm{near}}(0)$ the asymptotic distance ratio of the neighboring codes $n = \lfloor M/2 \rfloor - c$, we obtain
\begin{equation}
\delta_{\mathrm{near}}(0) = +\left(\frac{1}{2}\right).
\label{eq:asymptotic_half}
\end{equation}
This corresponds, in Fig.\ \ref{fig:ch4_profile_zoom}, to the neighboring code curves converging to $(0.0, 0.5)$ as $M \to \infty$.\footnote{The cases $n = M/2 - 2$ and $n = (M-3)/2$ also converge to $(0.0, 0.5)$ as $M \to \infty$, although $D/N < 1/2$ holds for $M < 16$ and $M < 9$, respectively.}

Similarly, for the $n$vR codes with $n$ a positive constant independent of $M$, setting $n=c$ (i.e., $n$ is fixed), \eqref{eq:distance_ratio} readily gives $D/N \to 0$ ($M \to \infty$), i.e., denoting by $\delta_{\mathrm{fixed}}(0)$ the asymptotic distance ratio of the codes with fixed $n$,
\begin{equation}
\delta_{\mathrm{fixed}}(0) = +(0).
\label{eq:asymptotic_zero}
\end{equation}
This shows that the curve of the $n$vR codes converges to $(0.0, 0.0)$ as $M \to \infty$, decreasing along both axes.

\subsection{Distance Ratio Profiles of $n$vR Codes and Conventional Well-Known Codes}

Figure \ref{fig:Distance-ratio} shows the distance ratio profiles of the $n$vR codes and well-known codes such as Hamming codes and BCH codes, with $M$ as the parameter. Overall, the latter exhibit behavior similar to the Hamming bound and the VG (Varshamov-Gilbert) bound \cite{Peterson1972}. That is, along each curve of a fixed code length $N$, the values $D/N$ of these codes are monotonically decreasing functions of $r$ (sloping downward to the right) as the number of correctable errors $t$ decreases, where $r \to 1.0$ while $D/N \to 0$. The family of BCH curves straddles the VG bound as $N$ grows: for $N \le 255$ every code lies above the bound, at $N = 1023$ the curve runs approximately along it, and at $N = 8191$ most of the curve has fallen below it \cite{Peterson1972}. This reflects the classical fact that BCH codes are asymptotically bad.

In contrast, the values $D/N$ of the former are increasing functions of $r$ starting from $(0.0, 0.5)$ or $(0.0, 0.0)$, while the curves themselves increase as $M$ decreases, exhibiting distinctive behavior not seen in conventional codes.
Although the rate $r$ of the $n$vR code approaches $0$ as $M \to \infty$, the halfvR code, its neighboring codes, and the concatenation of the $n$vR codes in Proposition~\ref{prop2} have $D/N$ still close to $1/2$, exhibiting excellent properties. It is noteworthy that this property is retained even when $N$ becomes relatively large, and correspondingly $M$ also becomes relatively large.
On the other hand, for the Hadamard code and the first-order Reed-Muller (RM) code, $D/N = 1/2$ regardless of the value of $M$ (even as $M \to \infty$).

Note that the simplex code, the Hadamard code, the first-order RM code, and the $n$vR code seem to belong to the same category due to their similarity in the distance ratio profile.

\section{Concluding Remarks}

In this paper, we analyzed the characteristics of the $n$vR code derived from ECOC as a single code, and clarified its evaluation results. In particular, concatenating the codeword tables of the $n$vR codes preserves their properties, and the concatenation of the $n$vR codes in Proposition~\ref{prop2} maximizes the minimum distance among valid codeword tables of the same size while attaining the asymptotic distance ratio $1/2$.

The original evaluation of this code, including its evaluation when applied to multiclass classification problems, has already been presented in our series of papers \cite{Hirasawa2018}--\cite{Hirasawa2025S}. Using models such as artificial data and benchmark data as multiclass classification problems, we evaluated the probability of classification error and other measures \cite{Hirasawa2018}, thereby clarifying the influence that the results shown by the distance ratio profile have on classification performance, including the fact that the halfvR code achieves classification performance approaching that of the exhaustive code with a relatively short code length \cite{Hirasawa2022}. Furthermore, by extending the system evaluation model proposed by J.~Pearl and A. Crolotte \cite{PC79}, we also discussed Elasticity and Effective Elasticity \cite{HI90}, showing that the $n$vR code is sufficiently applicable to multiclass classification problems, its original target field \cite{Hirasawa2025S}.

However, the exploitation of the equidistance property \cite{James1998,Kobayashi2025} and the constant-weight property \cite{Brouwer1990} possessed by the $n$vR code remains insufficient, and this is left as a topic for future work.

\section*{Acknowledgment}
\textit{Generative-AI use disclosure.}~~  The authors used Anthropic's Claude (Opus 5.5) to improve the clarity, readability, and linguistic quality of the manuscript, to assist in checking the correctness of mathematical expressions, and to identify relevant prior work. All AI-generated suggestions were carefully reviewed by the authors, who take full responsibility for the accuracy and integrity of the final manuscript.

This research was partially supported by JSPS KAKENHI Grants 20K04462, 23K04293, and 24K20833.

\appendices
\section{}
\subsection{Proof of Theorem \ref{theorem1}} \label{ap:proof_theo1}
The code length equals the number of binary column vectors of length $M$ with exactly $n$ ones, which gives \eqref{eq:code_length} for $1 \le n < M/2$. The number of information symbols is self-evident from the definition. The minimum distance is the number of differences between 0s and 1s in vector $\boldsymbol{c}_i$ and vector $\boldsymbol{c}_{i'} \, (i \neq i')$, that is, the number of patterns where $\boldsymbol{c}_i$ is 1 and $\boldsymbol{c}_{i'}$ is 0, which is $\binom{M-2}{n-1}$, and conversely the number of patterns where $\boldsymbol{c}_i$ is 0 and $\boldsymbol{c}_{i'}$ is 1, which is also $\binom{M-2}{n-1}$. Therefore, combining both gives $2\binom{M-2}{n-1}$.
The above discussion holds for $1 \le n < M/2$, where $w_n^{\mathrm{r}(M)} = \tilde{w}_n^{\mathrm{r}(M)}$ contains every column of weight $n$. For $n = M/2$, the table \eqref{eq:half_vs_rest} retains exactly one column from each complementary pair of columns of weight $M/2$. Since the two columns of a pair separate the same pairs of rows, both the code length and the distance between any two rows are halved, which gives $N = \binom{M}{n}/2$ and $D = \binom{M-2}{n-1}$.
\qed

\subsection{Proof of Proposition \ref{prop1}} \label{ap:proof_prop1}
Since $n + n' < M$ for distinct $n, n' \in S$, the columns of $w_n^{\mathrm{r}(M)}$ and $w_{n'}^{\mathrm{r}(M)}$ are neither identical nor complementary, and thus $[w_n^{\mathrm{r}(M)}]_{n \in S}$ is valid. The code length and the Hamming distances are additive under concatenation, which gives $N_S$ and, by Corollary~\ref{cor3}, $D_S$; the nonlinearity follows from Corollary~\ref{cor2}, since no row is all-zero. If $M/2 \notin S$, the code has constant weight by Corollary~\ref{cor4}; otherwise, the difference between the weights of the first row and the other rows of $w_{M/2}^{\mathrm{r}(M)}$ shown in the proof of Corollary~\ref{cor4} remains after concatenation.
\qed

\subsection{Proof of Corollary \ref{cor1}} \label{ap:proof_cor1}
Every nonconstant binary column of length $M$ has weight in $\{1, 2, \ldots, \lfloor M/2 \rfloor\}$, or its complement does, and both hold only when the weight is $M/2$. Hence the concatenation $[w_1^{\mathrm{r}(M)}, w_2^{\mathrm{r}(M)}, \ldots, w_{\lfloor M/2 \rfloor}^{\mathrm{r}(M)}]$ contains exactly one column from each of the $(2^M - 2)/2 = 2^{M-1} - 1$ complementary pairs of nonconstant columns; for $n = M/2$ this is ensured by \eqref{eq:half_vs_rest}. Thus $N = 2^{M-1} - 1$. For two distinct rows, exactly $2^{M-1}$ of all $2^M$ columns separate them, and the two columns of a complementary pair either both separate them or both do not. Hence the two rows differ in $2^{M-2}$ columns of the concatenation. Since $w_{\mathrm{exh}}^{*(M)}$ in Section~II-B is also obtained by keeping one column from each complementary pair, the two tables coincide up to permutation of the bit positions within the row vectors and complementation of the column vectors.
\qed

\subsection{Proof of Proposition \ref{prop2}} \label{ap:proof_prop2}
Let $W$ be any valid $M \times N_{S_t}$ codeword table, and let $h_j$ be the weight of its $j$th column after complementing it if necessary so that $1 \le h_j \le \lfloor M/2 \rfloor$. Since the $j$th column distinguishes $h_j(M - h_j)$ pairs of codewords, the minimum distance of $W$ is at most $\binom{M}{2}^{-1} \sum_{j} h_j(M - h_j)$. By Lemma~\ref{lemma:column_op}, $W$ contains at most $N_n$ columns of weight $n$, and since $h(M-h)$ is increasing in $h \le \lfloor M/2 \rfloor$, this bound is maximized by $[w_n^{\mathrm{r}(M)}]_{n \in S_t}$, which attains it because its code is equidistant by Proposition~\ref{prop1}.
\qed

\end{document}